# Plasma Radiation Studies During Inductively Driven Pellet-Induced Disruption Mitigation Experiments on the ADITYA-U Tokamak

**Ashok K. Kumawat[1,2], Santosh P. Pandya[1], Praveena Kumari[1], Kumarpal Sinh Jadeja[1], Shwetang N. Pandya[1], Komal[1,2], Injamul Hoque[1,2], Suman Aich[1,2], Soumitra Banerjee[1,2], Bharat Hegde[1,2], Subhojit Bose[1], Dipexa Modi[4], Rohit Kumar[1], Harshita Raj[1,2], Suman Dolui[1,2], Ananya Kundu[1,2], Ruchi[1,2], Vinod H. N.[1,2], Ankit Patel[1], Kaushal M. Patel[1], Priyanka Verma[1], Kunal Shah[1], Subhadip Das[1], Vishal Sharma[4], Nilam Ramaiya[1], Vismay Raulji[1], Praveenlal E.V.[1], Kalpesh Galodiya[1], Devilal Kumawat[1], Asha Adhiya[1], Kumudni Tahiliani[1], Malay B. Chowdhuri[1], Saroj Kumar Jha[3], Neeraj Shiv[3], Sambaran Pahari[3], Rakesh L. Tanna[1], Joydeep Ghosh[1,2]**

[1]Institute for Plasma Research, Bhat, Gandhinagar 382428
[2]Homi Bhabha National Institute (HBNI), Training School Complex, Anushaktinagar, Mumbai 400094
[3]Bhabha atomic research centre (BARC), Mumbai
[4]Pandit Deendayal Energy University (PDEU), Gandhinagar, India.

E-mail: ashok.kumawat@ipr.res.in, ashokkumawat8501@gmail.com

## Abstract

Disruption mitigation experiments using heavy solid impurities were carried out to investigate the reduction in heat loads on plasma-facing components by radiating the stored plasma energy and externally supplied energy, which is crucial for the safe operation of large tokamaks. Lithium titanate ($Li_2TiO_3$) with varying injected quantities, tungsten (W), and their mixture were used to disrupt the plasma. Various diagnostics were employed to investigate impurity–edge plasma interactions, impurity penetration, and the spatio-temporal evolution of impurity distribution across the poloidal cross-section using two multichannel AXUV bolometers. The inside-out thermal quench has also been observed in a few IPI-induced disruptions, which is a favourable condition for disruption mitigation in large-scale tokamaks. The dependence of the thermal quench (TQ) and current quench (CQ) times on the injected impurity quantity was investigated, revealing distinct trends for different impurity species and mixtures. The radiated energy and radiated energy fraction were estimated to quantify the energy dissipation through radiation during disruption mitigation. The results show that the CQ phase contributes approximately 40–50% of the total radiated energy, whereas the TQ phase contributes less than 10%, with the remaining energy radiated during the pre-thermal-quench and current-flattening phases. The total radiated energy fraction during disruption mitigation lies in the range of 35–75 % and shows an increasing trend with increasing injected impurity quantity.

## 1. Introduction

Plasma disruptions in tokamaks are characterized by a rapid loss of plasma confinement and stability, often accompanied by a sudden release of thermal energy and a rapid decay of the plasma current. Several physical mechanisms responsible for triggering plasma disruptions have been identified in tokamaks. These include magnetohydrodynamic (MHD) instabilities driven by spatial gradients in the pressure and current density profiles, high plasma pressure approaching the Troyon beta limit [1], low edge safety factor (q), which can lead to the excitation of kink and tearing modes [2], operation near or above the plasma density limit (the Greenwald density limit) [3], and loss of plasma equilibrium. However, despite significant advances in understanding these mechanisms, further research is required to fully understand the complex physics governing plasma disruptions in tokamaks. Plasma disruption is a major challenge in the operation of large-scale tokamaks, where the input power to the plasma is substantial. The stored plasma energy can be rapidly lost to the plasma-facing components (PFCs) and first wall within a few milliseconds, resulting in large heat loads [4, 5]. In larger-scale tokamaks such as ITER and DEMO, the heat load on the PFCs could be sufficiently large to damage or melt them [6]. Therefore, disruption avoidance and mitigation are crucial for the safe and reliable long-term operation of tokamaks. Disruption mitigation experiments have been carried out on various tokamaks, such as JET [7], DIII-D [8], ASDEX-U [9], J-TEXT [10], KSTAR [11], Alcator C-Mod [12] etc., by injecting large amounts of impurities to radiate the stored thermal energy from the plasma. These experiments have been performed to study the following factors in tokamak plasmas:

i. **Heat load reduction:** Injected impurities interact with the plasma, absorb the stored thermal energy, and radiate it, resulting in a thermal quench (TQ), characterized by a sudden loss of the stored thermal energy. A high fraction of the stored energy must be radiated to reduce the heat load on the plasma-facing components (PFCs) [13] and achieve successful disruption mitigation.

ii. **Magnetic forces minimization:** After the thermal quench, the plasma becomes highly resistive, and the magnetic energy stored in the poloidal magnetic field generated by the plasma current is dissipated as the plasma current decays on its resistive time scale. This rapid change in the plasma current induces currents in nearby conducting mechanical structures and can produce large $\vec{J} \times \vec{B}$ forces [14], which may be sufficient to displace or deform heavy structures. Additionally, the current-quench time must be carefully controlled: a very slow current quench can lead to the development of significant halo currents [15], in which part of the plasma current is diverted through the vacuum vessel due to vertical displacement of the plasma, whereas a very fast current quench can induce large eddy currents in the surrounding conducting structures and vessel walls.

iii. **Runaway electrons mitigation or suppression:** Thermal electrons gain massive amounts of energy (>100 keV to tens of MeV) from the toroidal electric field in the plasma. These electrons can further generate other runaway electrons and deteriorate plasma confinement. These electrons can also damage the PFCs during collisions [16]. Therefore, runaway electron mitigation is very important for safe plasma operation. The core plasma density must be increased sufficiently during impurity injection to suppress runaway electron generation.

Therefore, disruption mitigation experiments must be optimized to achieve the above-described objectives in tokamaks. In this study, the scope is specifically limited to characterizing impurity penetration from the plasma edge toward the core, heat load and quantifying the radiated energy and radiated energy fraction during impurity-pellet injection (IPI)-based disruption mitigation experiments in the ADITYA-U tokamak. The influence of impurity penetration on the thermal and current quench characteristics is also examined.

Generally, two kinds of disruption mitigation system (DMS) systems are used in tokamaks. The first is massive gas injection (MGI), in which a heavy gas is injected into the plasma due to the pressure gradient, with the reservoir pressure ranging from 10 bar to hundreds of bars. Eddy current-driven valves with a large opening diameter are used to inject the gaseous impurity into the plasma [17]. The second is shattered pellet injection (SPI), in which the injected gaseous impurity is cooled to cryogenic temperatures to make it solid. The frozen solid impurity is then driven by the pressure difference and made to hit a bent tube or metal target to shatter it before being injected into the plasma, thereby achieving maximum poloidal spreading of the impurity. The SPI system is more complicated but provides a higher injection speed, results in faster assimilation (the fraction of particles entering the plasma relative to the total number of injected particles), and deeper penetration [18, 19], offers a large radiation fraction, reduced heat load on PFC’s and better runaway suppression than MGI.

Disruption mitigation experiments in ADITYA-U employed a novel DMS techniques based on inductively driven pellet injection (IPI) [20], as described in Section 2. The IPI system has the advantage of injecting solid powder impurities into the plasma at high speeds without requiring cryogenic freezing, unlike the SPI system. It also offers the potential for effective impurity penetration into the plasma core, allowing the core plasma to dissipate stored thermal energy first without significantly disturbing the outer-edge plasma flux surfaces. This type of core-first energy dissipation is known as an inside-out thermal quench [21]. In this magnetic configuration, the outer flux surfaces can reduce conductive heat transport and trap convective particles, potentially resulting in a significant reduction in the heat load on plasma-facing components (PFCs). In addition, the IPI-based disruption mitigation system (DMS) offers the flexibility to explore disruption mitigation experiments using various types of solid impurities and impurity mixtures. These characteristics make the IPI system highly relevant for potential applications in ITER disruption mitigation.

The disruption mitigation experiments have been carried out using an inductively driven pellet injector (IPI) system to inject the heavy impurities such as $Li_2TiO_3$, Tungsten (W) and their mixture in the plasma. The impurity injection speed using IPI remains in the range 100-250 m/s [20]. Use of $Li_2TiO_3$ solid powder has an advantage of lithium (Li) coating on the first wall during its ablation, which is an advantage for the subsequent plasma shots due to its low Z number [22] while Tungsten was used for deep impurity penetration for abrupt heat loss of the core plasma.

In this article, Section 2 describes the ADITYA-U tokamak, IPI pellet driven system and diagnostics and their employed for the data analysis. Section 3 presents the details of the disruption mitigation experiments carried out on the ADITYA-U tokamak, and Section 4 summarizes the results of impurity–plasma spatial interactions and the key physics findings of these experiments, including inside-out cooling, the temporal evolution of TQ and CQ times with the injected impurity quantity, and the radiated energy and radiated energy fraction during the disruption mitigation phase.

## 2. Experimental Set up and Diagnostics

### 2.1 ADITYA-U Tokamak

ADITYA-U is a medium-sized tokamak, and its parameters are listed in Table 1. It has a graphite toroidal belt limiter on the high-field side (inner wall) and two poloidal graphite limiters. The ADITYA-U tokamak is also equipped with graphite divertor plates on the upper and lower sides for single- and double-null plasma shaping [22]. It has an electron cyclotron resonance heating (ECRH) system and an ion cyclotron resonance heating (ICRH) system for plasma heating, while a low-hybrid current drive (LHCD) system is used primarily for plasma current drive. The horizontal plasma position is controlled in real time using fast feedback (FFB) coils connected to a dual-polarity power supply. Two optical-fibre-based H-$\alpha$ signals from opposite bottom-edge locations are used to monitor the horizontal movement of the plasma column. These signals are fed into a proportional-integral-derivative (PID) controller, which provides the required current to the FFB coils to control the horizontal plasma position.

**Table 1: Typical Parameters of ADITYA-U tokamak**

| **Parameters** | **values** |
| --- | --- |
| Major Radius, $R_0$ (cm) | 75 |
| Minor Radius, a (cm) | 25 |
| Toroidal Magnetic Field, $B_T$ (T) | 0.9 - 1.5 |
| Plasma Current, $I_P$ (kA) | 100 - 200 |
| Plasma Duration (ms) | 100 - 600 |
| Core Plasma Density, ne ($m^{-3}$) | 1 - 5 × $10^{19}$ |
| Core Plasma Temperature, $T_e$ (eV) | 300 - 500 |
| Input Power, $P_{in}$ (kW) | 200 - 400 |

Additionally, hydrogen glow discharge cleaning is employed for wall conditioning every day before plasma shots, and the impurity gases in the vessel are monitored using a residual gas analyser (RGA). An ultra-high vacuum of the order of $10^{-8}$ – $10^{-9}$ mbar is achieved in the vacuum vessel using two cryopumps and two turbomolecular pumps.

## 2.2 Inductively Driven Pellet Injection (IPI) System

For the first time on any tokamak, an inductively driven pellet injector (IPI) system was employed for solid impurity injection in disruption mitigation experiments apart of MGI and SPI. The IPI is based on Faraday’s law of electromagnetic induction. The CAD design of the mounted IPI system is shown in Fig. 1(a). A metallic cylindrical cartridge filled with the solid impurity to be injected is placed inside a flyway tube surrounded by two solenoidal coils. A capacitor bank is used to provide a rapidly changing electric current through the solenoid coils. The change in magnetic flux generates an induced voltage in the cartridge and produces surface current in the metallic cartridge. The cartridge current $(I_c)$ and the radial component of the magnetic field $(B_r)$ at the solenoid edge produces an axial force on the cartridge, driving it toward the plasma as shown in Fig. 1(b). The solenoidal coils accelerate the cartridge and provide it with additional momentum. Finally, the cartridge hits a stopper and injects the impurity into the plasma by transferring its momentum to the impurity. It injects the impurity into the plasma at a speed ranging from 100 to 250 m/s, depending on the solenoid current, while the flight time for the impurity to reach the plasma edge remains in the range of 4 - 5 ms. The IPI system is briefly described in Ref. 20.

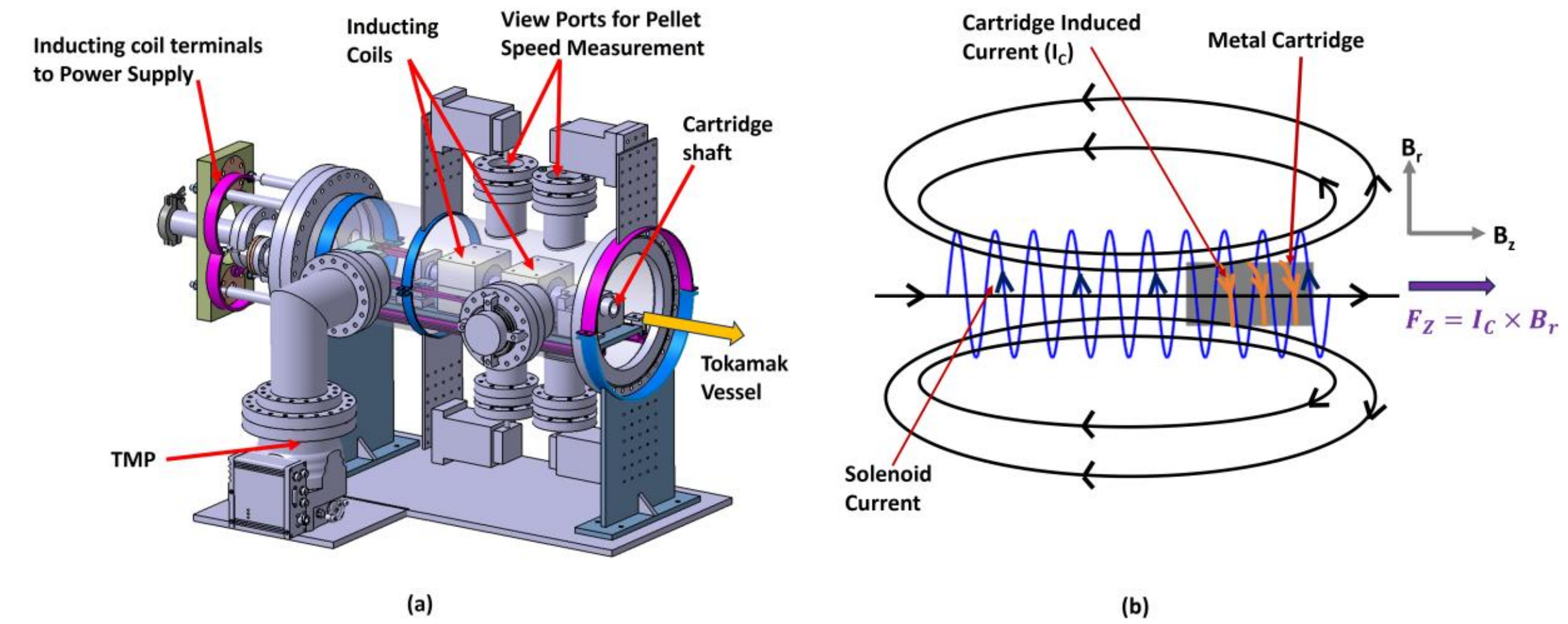

*Fig. 1. (a) CAD image of the IPI system (b) Schematic of the pellet drive mechanism in IPI system.*

## 2.3 Diagnostics

Various diagnostics are used to analyse the spatial and temporal radiation distribution and other plasma parameters during disruption mitigation experiments in the ADITYA-U tokamak. The spatial and temporal distribution of radiation was estimated using two 16-channel AXUV bolometer arrays installed at the toroidally separated radial port 12 and top port 20, respectively, as shown in Fig. 2, which illustrates the locations of all diagnostics used during the disruption mitigation experiments. The newly installed radial AXUV (R-AXUV) bolometer is primarily designed to map the radiation distribution across the entire plasma cross-section (fields of view shown in Fig. 2) of the ADITYA-U tokamak, while the vertical AXUV (V-AXUV) bolometer was installed previously. Both AXUV array bolometers consist of a silicon-barrier photodiode array (Model: AXUV16ELG) manufactured by International Radiation Detectors (IRD). Each has a total of 16 detector elements, with each element viewing a specific region of the plasma cross-section. The photodiode array is mounted on a dedicated ceramic socket (Model: AXUV16ELCS) to electrically isolate the detectors from the surrounding metallic structure of the bolometer assembly.

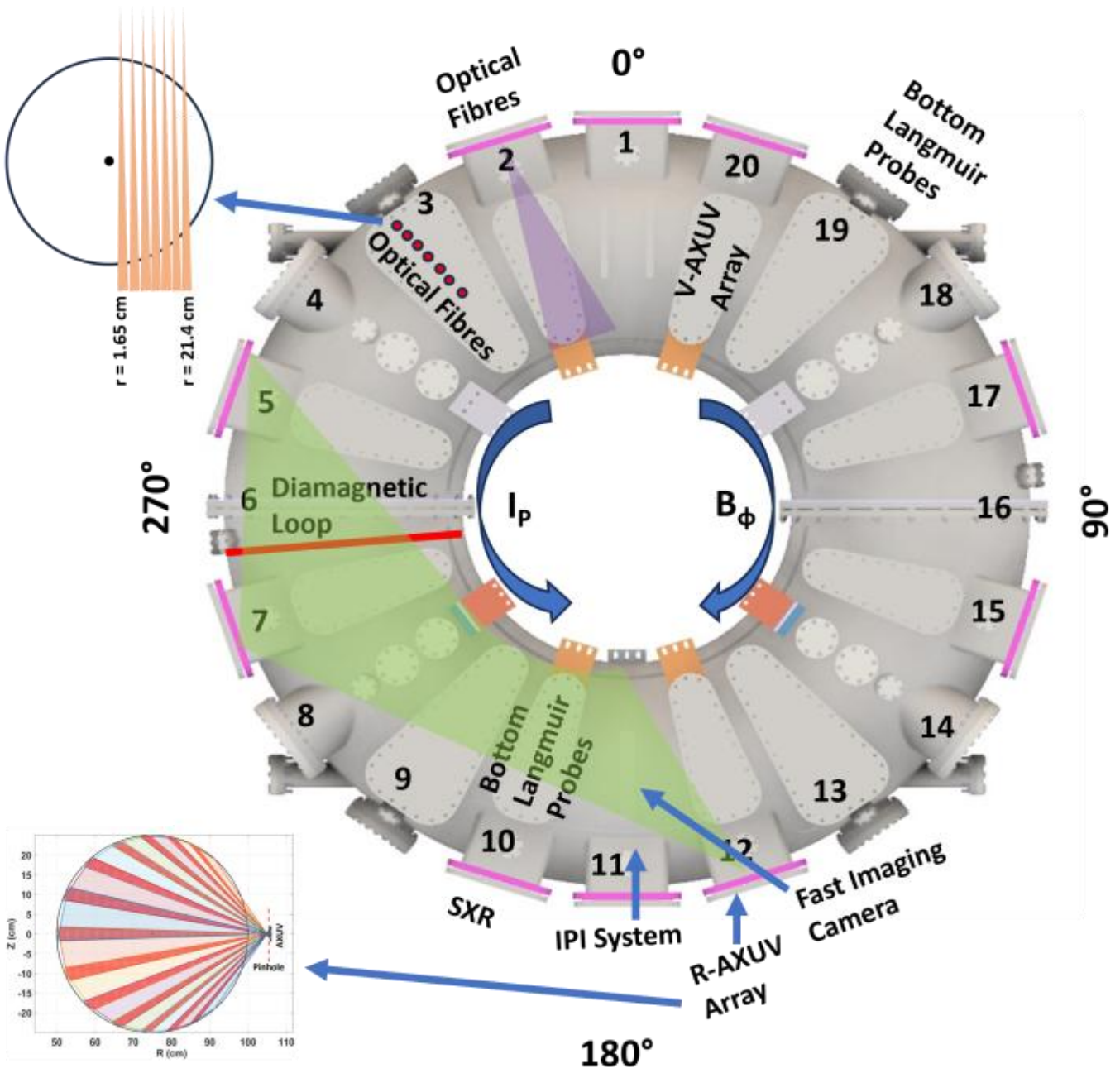

*Fig. 2. (a) Top view of the ADITYA-U vessel showing the locations of the installed diagnostics used for data analysis.*

Apart of bolometers, other various diagnostics were also used to analysis the plasma data during disruption mitigation experiments. Visible spectroscopy data were used to obtain the H-alpha, carbon (C III), and oxygen (O II) impurity emission lines. A soft X-ray (SXR) diagnostic was used to monitor the core SXR emission. The SXR diagnostic uses a silicon-barrier photodiode placed behind a beryllium (Be) foil to filter out visible radiation. Langmuir probes (LPs) were used to measure the plasma edge density and temperature, which were used to estimate the heat flux during disruption mitigation experiments. Additionally, a diamagnetic loop and a fast camera were used to estimate the stored thermal energy and to obtain fast imaging of the plasma, respectively.

# 3. Disruption Mitigation Experiments

Disruption mitigation experiments have been carried out on the ADITYA-U tokamak using solid impurities. $Li_2TiO_3$, tungsten (W) and a mixture of $Li_2TiO_3$ – W with different quantities were injected into the plasma using the IPI system to study their effect during the disruption.

$Li_2TiO_3$ impurity pellets with varying quantities of 50, 200, and 250 mg were injected into the plasma. Additionally, a mixture of $Li_2TiO_3$ and W, with 200 mg of each impurity, as well as 200 mg of W alone, was injected into the plasma for disruption mitigation experiments.

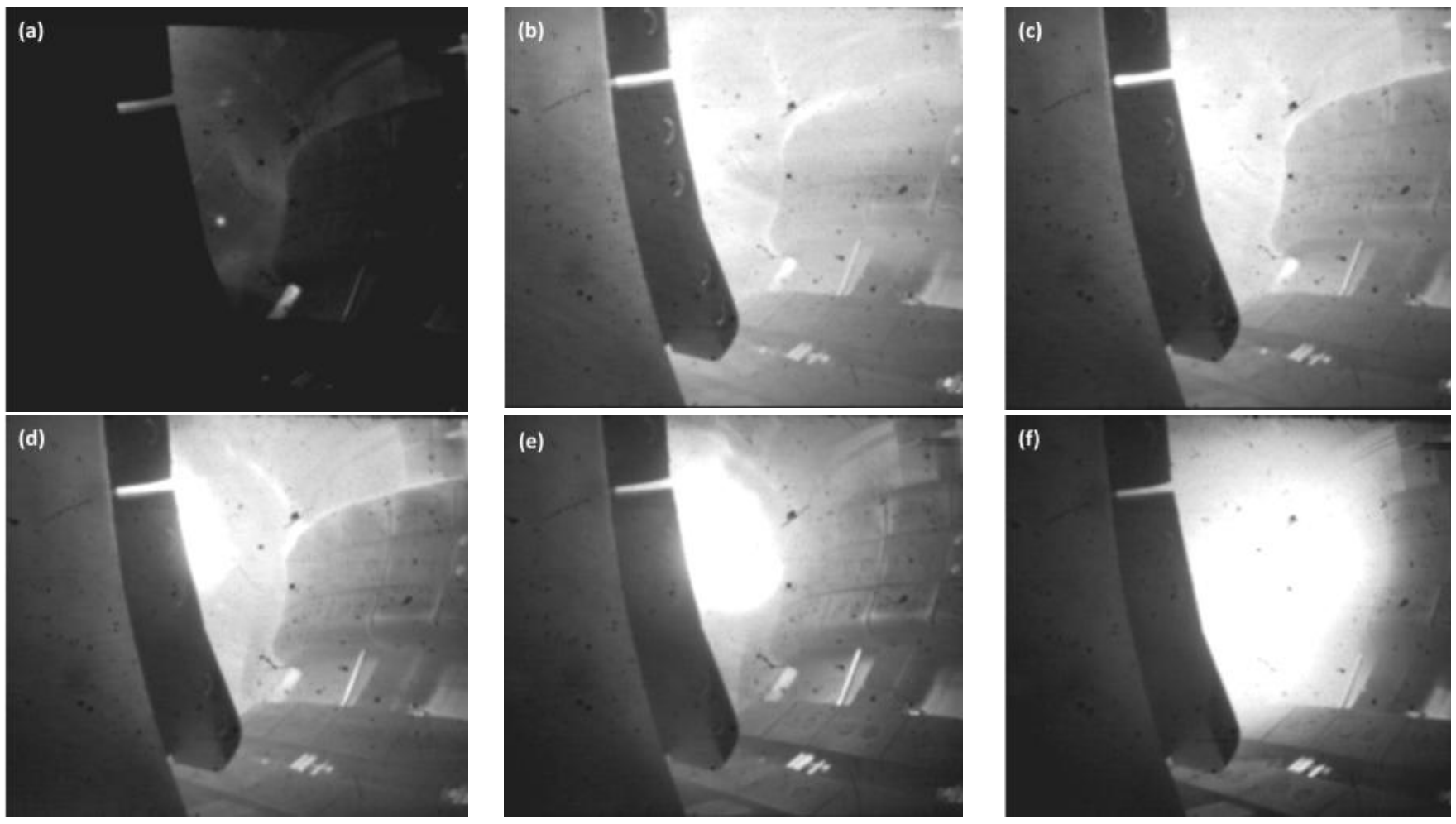

*Fig. 3: Fast-camera view of injected impurity interaction with plasma at (a) plasma edge (b) between radially outward region and plasma core (c) plasma core region (d) plasma core to radially inward region (e) limiter (f) scatter view of the impurity particles at the limiter.*

The temporal evolution of impurity penetration from the plasma edge into the plasma during an IPI discharge, as recorded by a fast camera, is shown in Fig. 3. It is observed that a certain fraction of the injected impurity particles passes through the plasma without undergoing complete ionization and subsequently strikes the limiter, indicating low impurity assimilation into the plasma. Nevertheless, impurity assimilation fraction has to be estimated using proven impurity assimilation theoretical models. The plasma disruption parameters, with and without impurity injection, are plotted on the left side of Fig. 4. The green shaded region represents the total disruption time during IPI impurity injection. The effect of impurity interaction in the edge and core regions can be observed from the rise in the H-alpha signal (line integrated signal passing though the edge as shown in Fig. 2) and core SXR signal, respectively.

The radiation dynamics measured using the AXUV bolometers during each IPI injection exhibited different characteristics depending on the edge interaction and core penetration of the injected impurities. The total disruption time, including the thermal quench (TQ) and current quench (CQ) durations, radiated energy and radiation energy fraction during disruption mitigation were found to vary with the type and quantity of the injected impurities, as well as with the use of impurity mixtures. These results are discussed briefly in the section 4.4.

The IPI shots with impurity type and their quantities are tabulated in Table 2 and the shot (#39337) parameters just after the impurity injection (250 mg $Li_2TiO_3$) are shown on the right side of Fig. 4 during the pre-thermal-quench (PTQ), thermal-quench (TQ), current-flattening (CF) and current-quench (CQ) phases. The R-AXUV spatial distribution of the radiation was captured up to shot #39350. In the subsequent shots (#39356 and #39375), the central chords of the bolometer were saturated. Therefore, these shots were excluded from the calculation of total radiated energy and radiation fraction analysis; however, the plasma- impurity edge interaction and core penetration information, as well as the TQ and CQ times, were included in the analysis.

**Table 2: Injected impurity type and quantity with shot number**

| Shot No. | Impurity Type | Quantity (mg) |
| --- | --- | --- |
| 39317 | $Li_2TiO_3$ | 50 |
| 39331 | $Li_2TiO_3$ | 200 |
| 39337 | $Li_2TiO_3$ | 250 |
| 39344 | $Li_2TiO_3$ | 200 |
| 39350 | $Li_2TiO_3$ + W | 200 + 200 |
| 39356 | $Li_2TiO_3$ + W | 200 + 200 |
| 39375 | W | 200 |

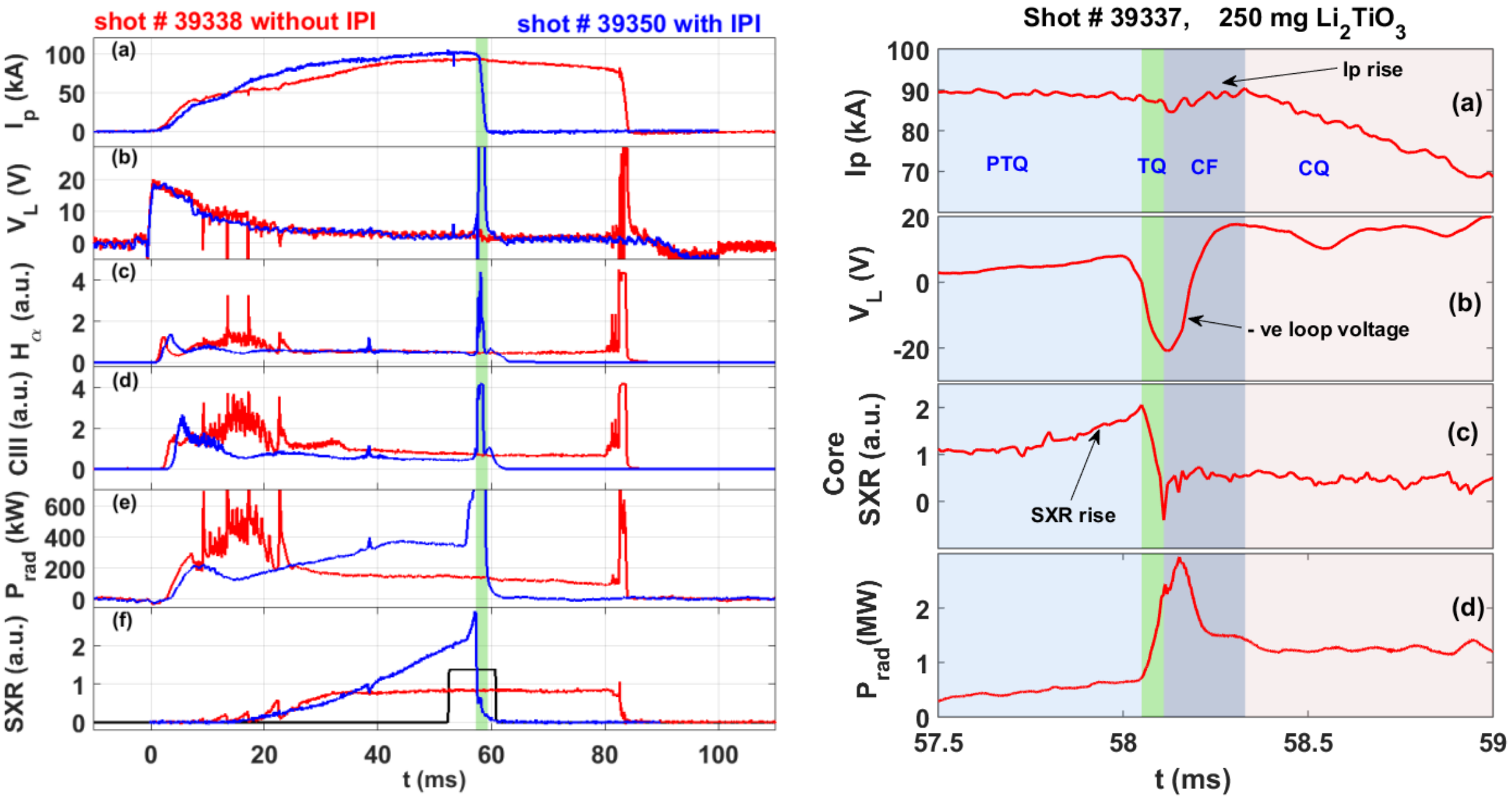

*Fig. 4. **Left:** Plasma parameters for standard shot #39338 and IPI shot #39350: (a) plasma current, (b) loop voltage, (c) Hα, (d) C-III emission, (e) radiated power, and (f) core SXR emission. The IPI trigger pulse starts at 52 ms (black). The green shaded region exhibits the total disruption time duration. **Right:** Disruption mitigation stage signals for IPI shot #39337 during pre-thermal quench (PTQ), thermal quench (TQ), current flattening (CF) and current quench (CQ), showing (a) plasma current, (b) loop voltage, (c) Core SXR signal, (d) total radiation power.*

The effect of impurity penetration into the plasma core can be seen from the rise in the SXR signal approximately 0.3 ms before the TQ. The plasma loses its thermal energy rapidly (within 0.06 ms) during the TQ. The loop voltage exhibits a sharp negative peak due to the redistribution of the peaked plasma current density profile into a less peaked or flat current density profile during the CF phase [23]. The degree of current density profile flattening reflects the extent of MHD mixing; therefore, a larger amplitude of the plasma current rise indicates stronger MHD mixing during disruption mitigation and lower impurity assimilation [21]. This could result in a high heat load and a low radiated energy fraction, which do not fulfil the objectives of disruption mitigation. Therefore, effective disruption mitigation requires enhanced impurity assimilation and accumulation within the plasma.

# 4. Experimental Results

This section presents the results of the IPI disruption mitigation experiments, focusing on the plasma–impurity interaction and the subsequent penetration of impurities from the plasma edge toward the core. The effects of impurity injection on the thermal quench and current quench durations are also investigated. In addition, the radiated energy and radiated energy fraction are evaluated to assess the effectiveness of the disruption mitigation process.

## 4.1 Plasma-Impurity Interaction and Core Penetration

The impurity–plasma interaction and subsequent impurity penetration from the outer plasma edge toward the core are briefly described. The IPI system is triggered at 52 ms, but the flight phase (time taken by the impurity to reach from IPI system to the plasma edge) is in the range of 3-5 ms depending on the impurity quantity. The initiation of plasma–impurity interaction is monitored using spatially distributed chords. The chord-length-normalized brightness signals of the R-AXUV bolometer during the disruption are shown in Fig. 5. Chord 1 of the R-AXUV bolometer is located at the bottom of the plasma, while the last chord (Chord 16) is located at the top of the plasma. Similarly, 16-channel V-AXUV bolometer array installed at top port 19 was used to observe the impurity monitor in the plasma. Chord 1 to chord 16 represent the radially outward to the radially inward view of the plasma. The corresponding changes in various plasma parameters due to impurity injection are shown in Fig. 6.

Varying quantities of $Li_2TiO_3$, tungsten (W), and a mixture of $Li_2TiO_3$ and W were used in the disruption mitigation experiments. In plasma shot #39317, 50 mg of $Li_2TiO_3$ was injected. The brightness signals in the edge region (chords 14, 15, and 16) start to rise at $t = 57$ ms, accompanied by a rise in the loop voltage. From the brightness spectrogram, it can be observed that the plasma core starts radiating at around $t = 58$ ms, indicating that the impurity reached the plasma core within approximately 1 ms. The V-AXUV bolometer measurements show that impurity radiation originates inside the plasma, extending from the core toward the high-field side (HFS). With time, the impurity particles appear to propagate toward the inner side of the plasma. At $t = 58$ ms, the core SXR signal starts to decrease, and at $t = 58.90$ ms, a minor disruption occurs due to the plasma interaction with the inner belt limiter, caused by an imbalance in the plasma equilibrium. The rapid rises in both the total radiated power and heat flux indicate the TQ during the first minor disruption. However, the plasma regains and loses its energy twice, as indicated in the spectrogram at $t = 60.8$ ms and 61.9 ms, which is also evident from the simultaneous rises in the total radiated power and edge heat flux. With the injection of 50 mg of $Li_2TiO_3$ impurity, the plasma retains its core energy; however, it loses equilibrium, causing the plasma to become dynamically unstable and eventually leading to disruption. Nevertheless, in discharges with higher injected impurity quantities, the plasma disruption is completely mitigated before the plasma loses equilibrium.

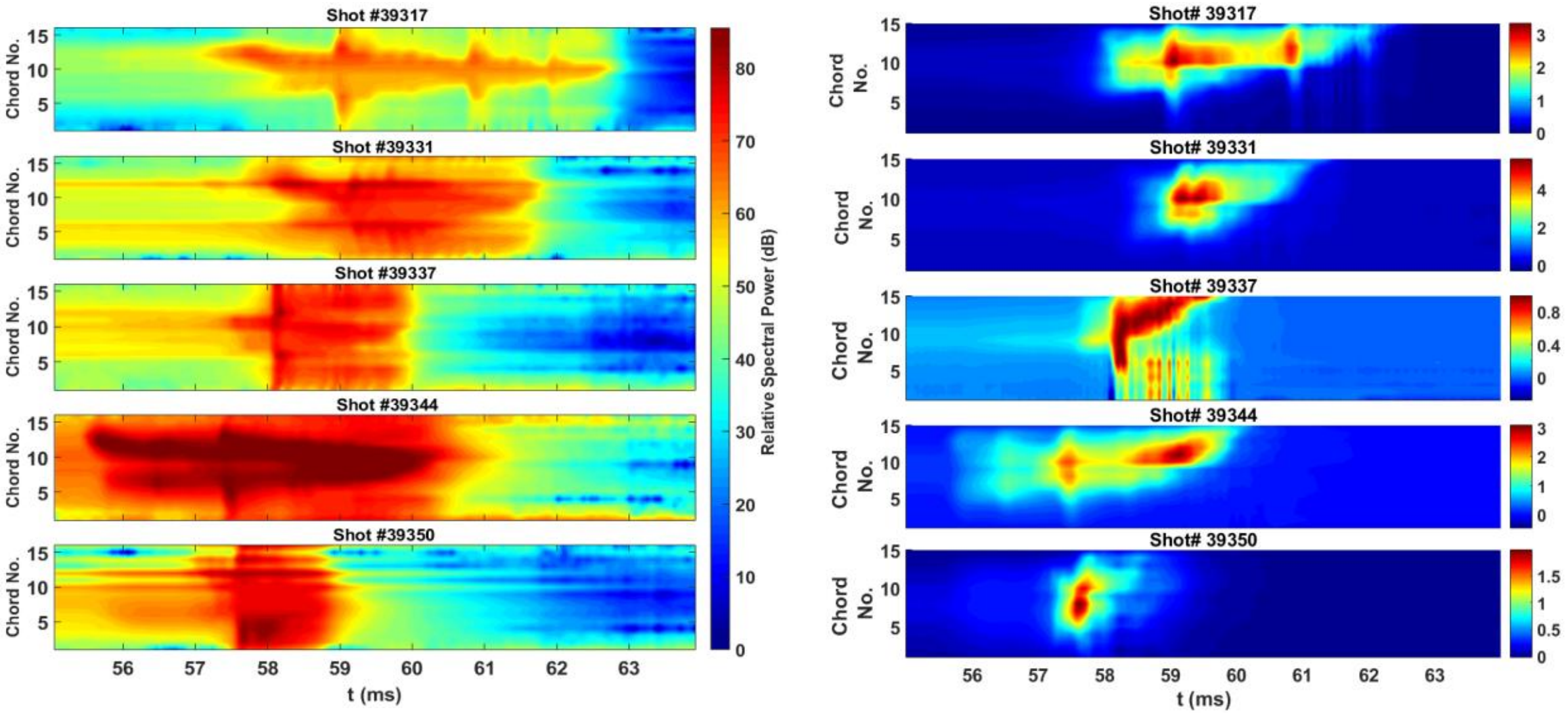

*Fig. 5. Chord averaged brightness spectrograms as a function of time during the disruption mitigation phase: (left) R-AXUV bolometer array and (right) V-AXUV bolometer array.*

In shot #39331, with 200 mg of $Li_2TiO_3$ injected, the impurity starts interacting with the edge plasma at 57.7 ms, resulting in an immediate rise in the loop voltage and radiated power. The R-AXUV chord brightness spectrogram indicates that the impurity gradually penetrates into the plasma and reaches the core on a millisecond timescale, indicating an impurity penetration speed of approximately 200 m/s, estimated from the plasma minor radius and the edge-to-core penetration time. The V-AXUV bolometer shows the same impurity penetration behaviour as observed in shot #39317. The impurity radiation originates deep within the plasma, extending toward the high-field side (HFS), and the impurities subsequently penetrate radially inward and accumulate on the HFS. The corresponding core SXR signal also rises rapidly during the PTQ phase and peaks at 58.70 ms, followed by a rapid TQ within 0.2 ms. The rise in the plasma current during the CF phase is very small, indicating better impurity accumulation, as described in Section 3. Therefore, the plasma radiated power increases, and the edge heat flux decreases just after the TQ, reflecting a significant reduction in the heat load on the PFCs and enhanced radiated fraction as shown in Fig. 12(b), thereby fulfilling a primary objective of disruption mitigation. The variation in the edge heat flux is almost out of phase with that in the radiated power.

The plasma interaction with 250 mg of injected $Li_2TiO_3$ impurity in shot #39337 is significantly different compared with that observed in shots #39317 and #39331. The plasma parameters for shot #39337 are briefly described on the right side of Fig. 4. The brightness signals in both the R-AXUV and V-AXUV spectrograms start to rise in the middle channels at $t$ = 57.6 ms, coinciding with the rise in the loop voltage. This indicates direct core penetration of the injected impurities. Initially, the radiation originates near the core channels; however, during the thermal quench, the impurity radiation spreads across the entire radial extent of the plasma cross-section, after which the impurities propagate radially inward until they strike the belt limiter. The amplitude of the plasma current rise is relatively higher, as shown in Fig. 6(a), indicating poor impurity assimilation within the plasma. Consequently, both the edge heat flux and radiated power increase abruptly during the TQ and CF phases, as shown in Fig. 7(c), in contrast to the behaviour observed in plasma shot #39331. Therefore, the injection of 250 mg of $Li_2TiO_3$ appears to represent an upper limit for the injection mass, beyond which the resulting increase in heat and radiation loads on the PFCs during the TQ becomes unfavourable.

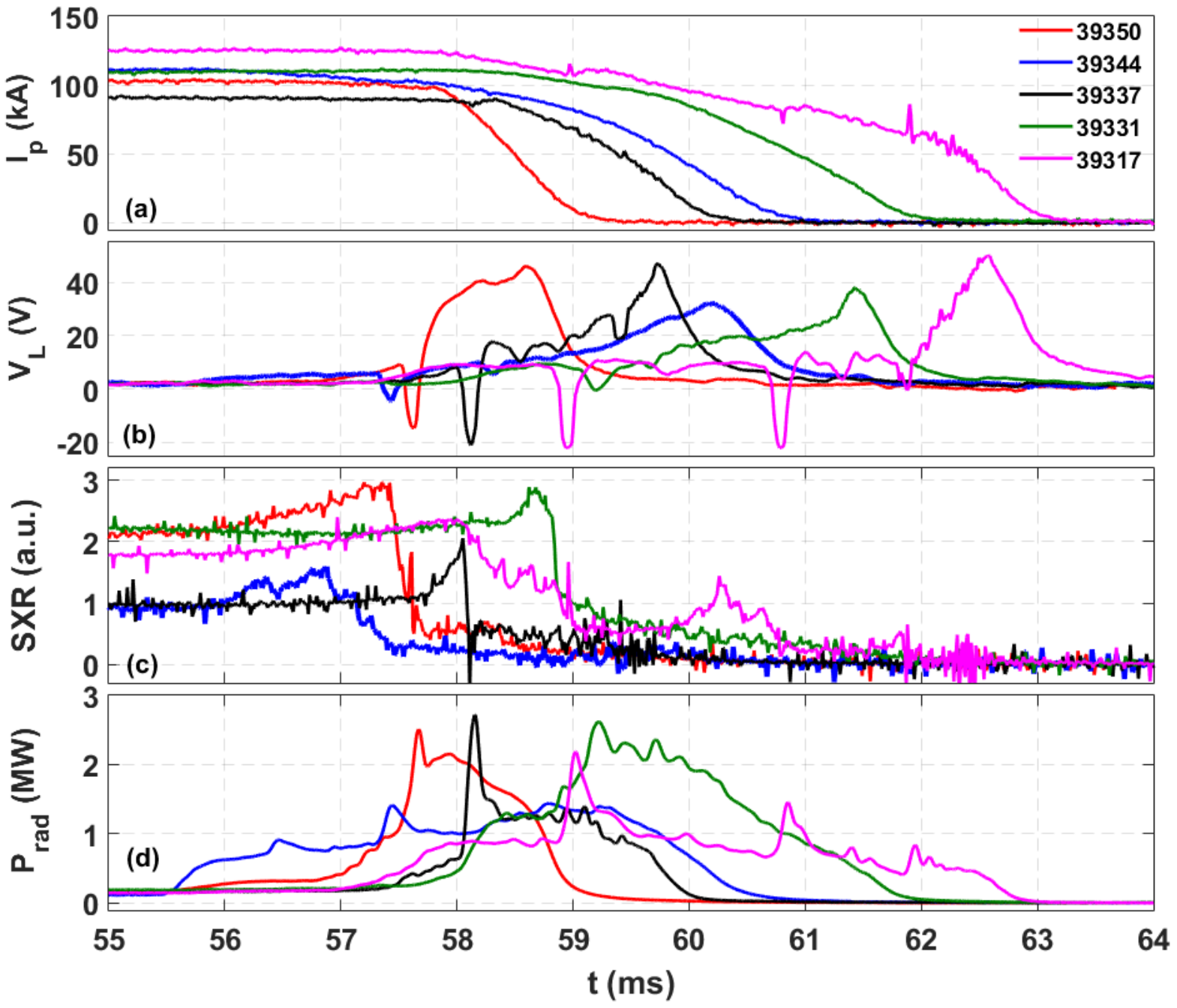

*Fig. 6. Plasma parameters during disruption time for IPI injection shots, showing (a) plasma current, (b) loop voltage, (c) core SXR signal, and (d) total radiation power.*

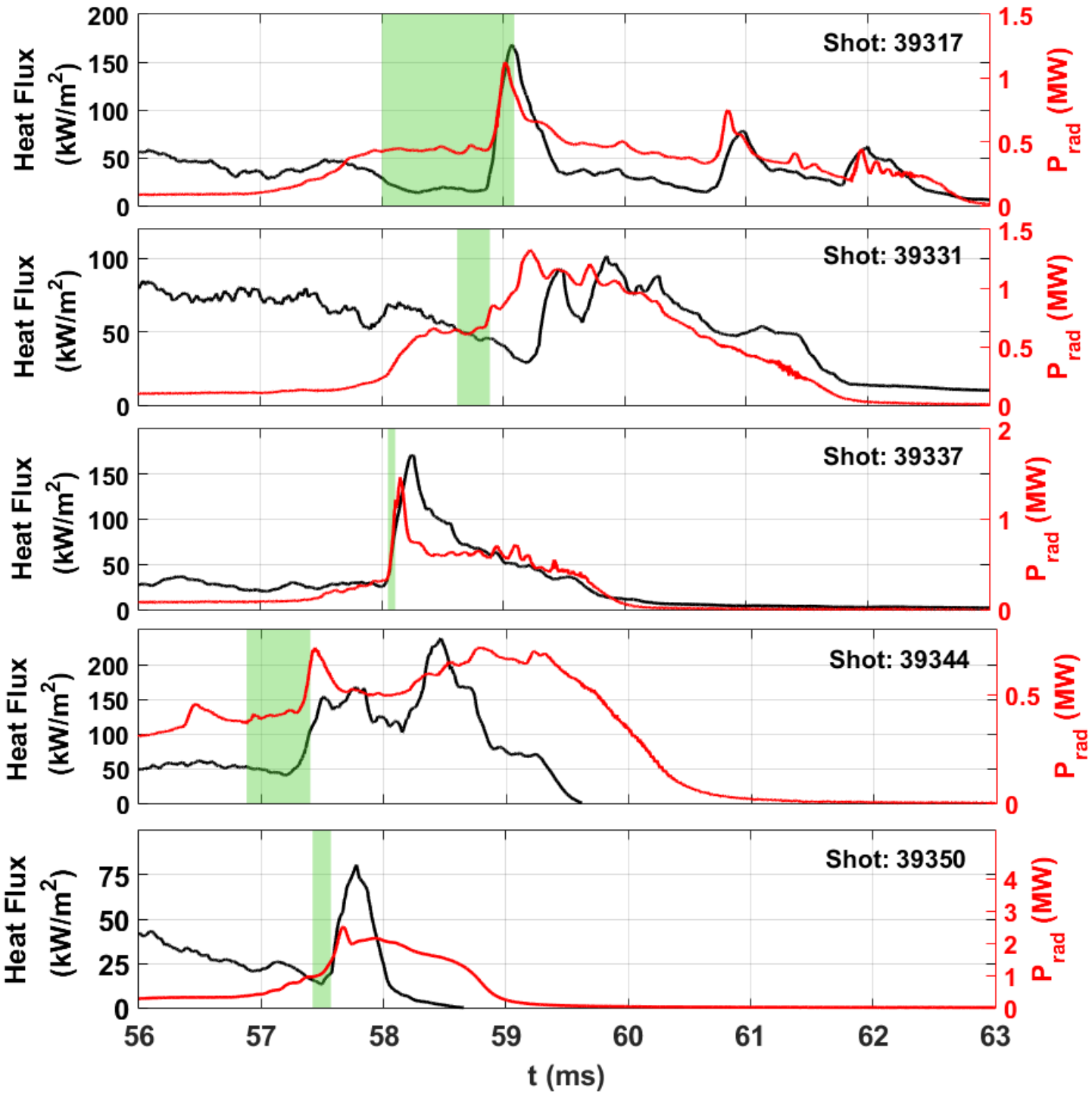

*Fig. 7. Edge heat flux and radiated power during impurity pellet injection for all IPI plasma shots. The green vertical shaded region indicates the TQ duration.*

Therefore, the 200 mg $Li_2TiO_3$ impurity injection was repeated in shot #39344. The interaction between the impurity and the edge plasma begins at 55.30 ms and it penetrates into the plasma core within 0.5 ms accompanied by radiation rise in the edge chord and the core chord of the R-AXUV bolometer. This penetration time is considerably shorter than that observed in shot #39331, despite the same injected quantity of $Li_2TiO_3$ impurity. The rise in the core SXR signal indicates that the plasma sustains the impurity interactions for approximately 1.5 ms before the TQ occurs at 56.8 ms. Both the radiated power and edge heat flux peak immediately after the end of the TQ, as shown in Fig. 7(d). However, the edge heat flux is lower than that observed in shot #39337 due to relatively better impurity assimilation, as indicated by the smaller rise in the plasma current during the CF phase compared with that in shot #39337. Similarly, the radiated power fraction is higher, as shown in Fig. 12(b). The R-AXUV brightness spectrogram and V-AXUV bolometer signals indicate that the impurities accumulate in the plasma core during the CQ phase, which is also associated with an increase in the radiated power during this phase.

The plasma in shot #39350 was disrupted by injecting a mixture of $Li_2TiO_3$ and W, with 200 mg of each impurity injected. The R-AXUV brightness spectrogram shows that the plasma starts to radiate just after 55 ms, representing the earliest arrival time at the plasma edge among all the previous IPI plasma discharges. V-AXUV bolometer signal indicate that the impurity completely accumulated in the core of the plasma which results the fast thermal quench. The plasma sustains its thermal energy for approximately 2.4 ms, before the thermal crash occurs at 57.4 ms. The edge heat flux begins to decrease during the pre-TQ phase, while the radiated power increases continuously until the TQ and reaches its peak immediately after the TQ, as shown in Fig. 7(e). The smaller plasma current spike during the CF phase also indicates better impurity assimilation. The high radiated power causes the signals from the five central chord channels to saturate at their maximum voltage levels. Hence, the radiated power measured during the disruption represents the maximum measurable power, as shown in Fig. 12(b). The edge heat load is also significantly reduced, making this impurity mixture the favourable for disruption mitigation. Two additional IPI plasma shots were performed after shot #39350. However, several central channels of the R-AXUV bolometer were saturated. Hence, these discharges were not considered for the radiation analysis.

The edge to core penetration time $(\Delta t_{edge-core})$ for the IPI shot number is calculated from the time delay between loop voltage rise onset to the SXR rise onset time during impurity injection shown in Fig. 8. It attributes that the impurity penetration time from the plasma edge to the core depends on the type and quantity of the injected impurity. It can be observed that the penetration time decreases with increasing impurity quantity.

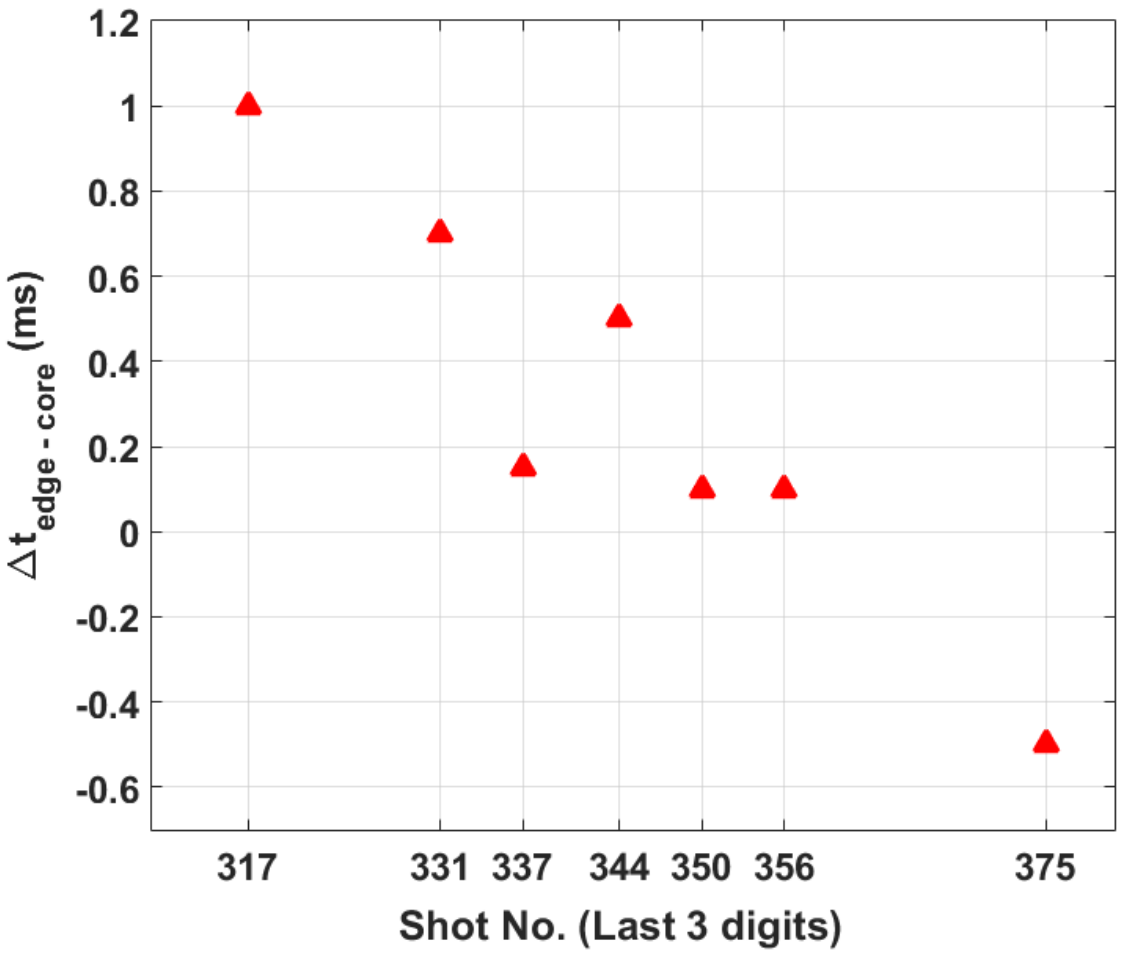

*Fig. 8: Time interval for impurity penetration from the plasma edge to the core as a function of the shot number.*

The penetration time remains relatively low and nearly constant for shots #39350 and #39356, in which a mixture of $Li_2TiO_3$ and W, with 200 mg of each impurity, was injected. In the case of pure W injection (# shot 39375), the core SXR signal starts to rise before the rise in the loop voltage, which is opposite to the behaviour observed in the other plasma shots. This could be attributed to the high melting point of tungsten (W) and the high injection speed.

## 4.2 Inside-Out Thermal Quench

The indication of inside-out TQ duration has been observed in several IPI discharges and is considered favourable for successful disruption mitigation in tokamaks. During inside-out TQ, the stored thermal energy is lost first from the plasma core while the outer magnetic flux surfaces remain intact, significantly reducing the conductive heat load on the PFCs [21] and increase the radiation energy fraction. Direct impurity penetration into the plasma core also increases the core density, thereby contributing to the suppression of runaway electrons. Therefore, disruptions exhibiting inside-out plasma are more favourable for successful disruption mitigation in large-scale tokamaks, such as ITER and DEMO, where the plasma input power is significantly higher.

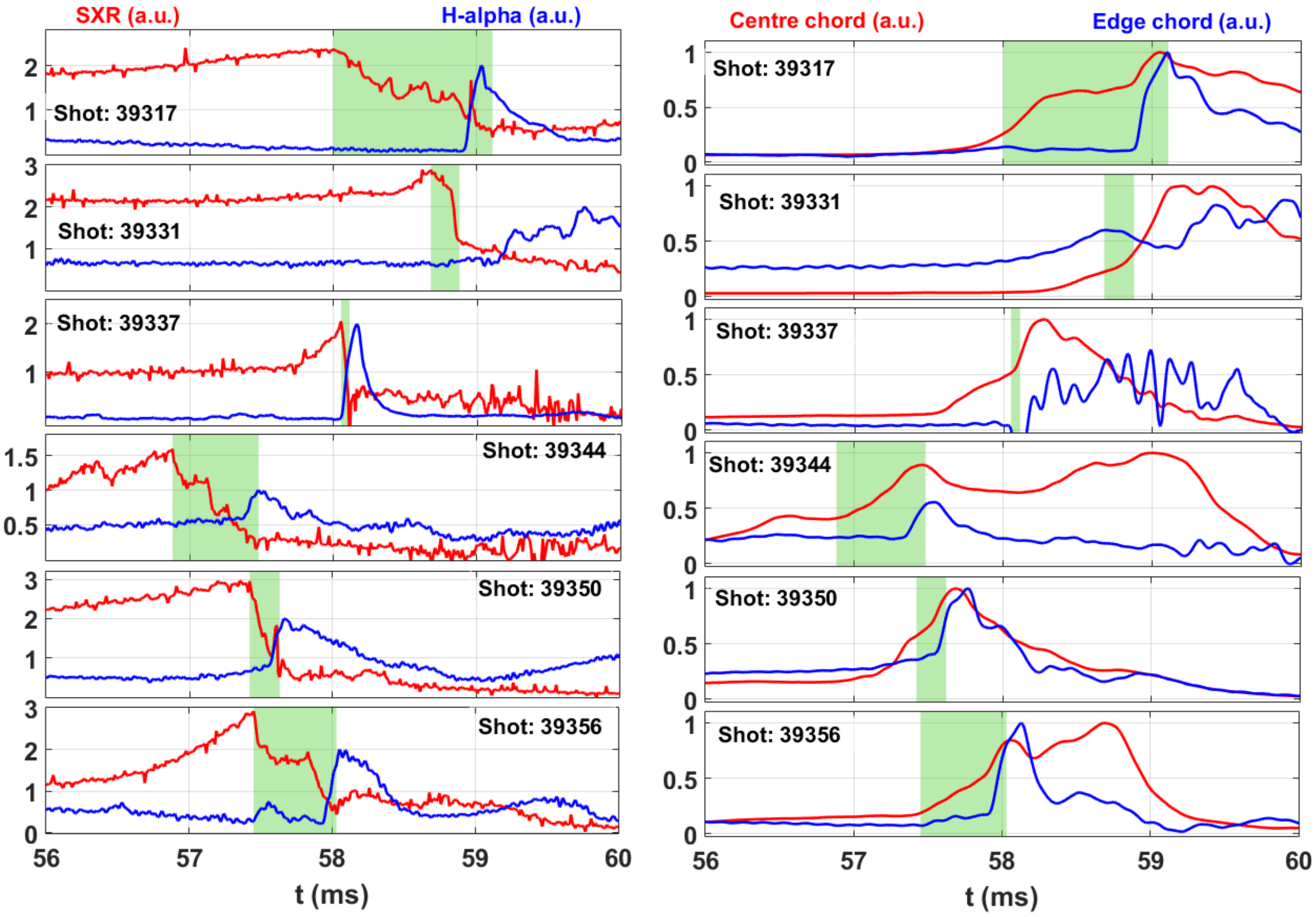

*Fig. 9. **Left:** Comparison of the core SXR and edge H-alpha signals. **Right:** Comparison of normalized core and edge chord signals from the V-AXUV bolometer during an IPI-induced disruption. The vertical dashed lines represent the TQ onset time.*

The primary evidence of inside-out TQ was obtained in some discharges from two signal observations. First, a time delay was observed between the sharp decrease in the core SXR signal (indicating the onset of TQ) and the rise in the edge H-alpha signal, as shown on the left side of Fig. 9. Second, a time delay was also observed between the signal rises in two V-AXUV bolometer chords passing through the plasma core and edge regions, respectively, as shown on the right-hand side of Fig. 9. The time delays observed in both sets of signals following the onset of the TQ onset time indicate inside-out TQ in shots #39317 and #39331. In these discharges, the decay of the core SXR signal begins before the rise in the edge H-alpha signal. Simultaneously, in shot #39317, the V-AXUV bolometer central chord signal rises significantly earlier than the edge chord signal following the onset of the TQ. In shot #39331, the central chord signal increases while the edge chord signal decreases (indicating a 180° phase difference between the two signals), which strongly suggests inside-out cooling. Furthermore, a reduction in the edge heat flux is observed during the TQ phase in these discharges.

In contrast, in shots #39337 and #39350, the changes in the SXR and H-alpha signals, as well as the rises in the central and edge chord signals of the V-AXUV bolometer, occur nearly simultaneously in the core and edge plasma regions, indicating the simultaneous interaction of the injected impurities with both regions of the plasma cross-section. These signals suggest simultaneous cooling of the core and edge regions rather than inside-out cooling.

In shots #39344 and #39356, the SXR signal decay begins before the rise in the H-alpha signal; however, the peaks in the central and edge chord signals of the V-AXUV bolometer occur nearly simultaneously in the core and edge regions, which does not categorically indicate inside-out TQ.

## 4.3. Thermal Quench (TQ) and Current Quench (CQ)

The time scales of the of TQ and CQ are very important for the safe disruption mitigation in bigger scale tokamak. The rapid loss of the thermal energy could also increase the heat flux at the PFC’s as can be seen from Fig. 7(c), where edge heat flux is very high at the end of the TQ. Similarly, CQ time scale must be optimized, because slow CQ can produce the EM loads due to halo currents, in case of vertical displacement time scale is larger than the CQ time scale [24], while fast CQ produces eddy currents through the vessel wall and other metallic components [25]. Therefore, disruptions must be mitigated in an optimum manner to reduce both the heat load on the plasma-facing components (PFCs) and the electromagnetic (EM) loads on the vacuum vessel and neighbouring structures.

Fig. 10 shows that, for pure $Li_2TiO_3$ impurity injection, both the TQ and CQ times decrease significantly with increasing impurity quantity injected into the plasma, as observed for shots #39317, #39331, 39337 (given in Table 2). This could be attributed to impurity penetration, enhanced plasma–impurity interactions, and the fraction of the injected impurity assimilated into the plasma. However, the TQ duration does not vary significantly with the quantity of injected impurity. For pure W injection, both the TQ and CQ durations exhibit trends opposite to those observed in the other IPI discharges. This could be attributed to the reduced ablation and assimilation of W within the plasma owing to its high injection velocity and high melting point.

However, the TQ times observed in disruption mitigation experiments using shattered pellet injection (SPI) on larger tokamaks are generally longer than those observed in the impurity powder injection (IPI)-induced disruptions in the ADITYA-U tokamak. For example, TQ times of approximately 6–10 ms have been reported for ITER [26], less than 10 ms for JET [27], and 3–5 ms for ASDEX-U [28]. In SPI-based disruption mitigation, the TQ time depends strongly on the composition and mixing ratio of the gases used in the frozen pellets, such as $D_2$–He and $D_2$–Ne mixtures.

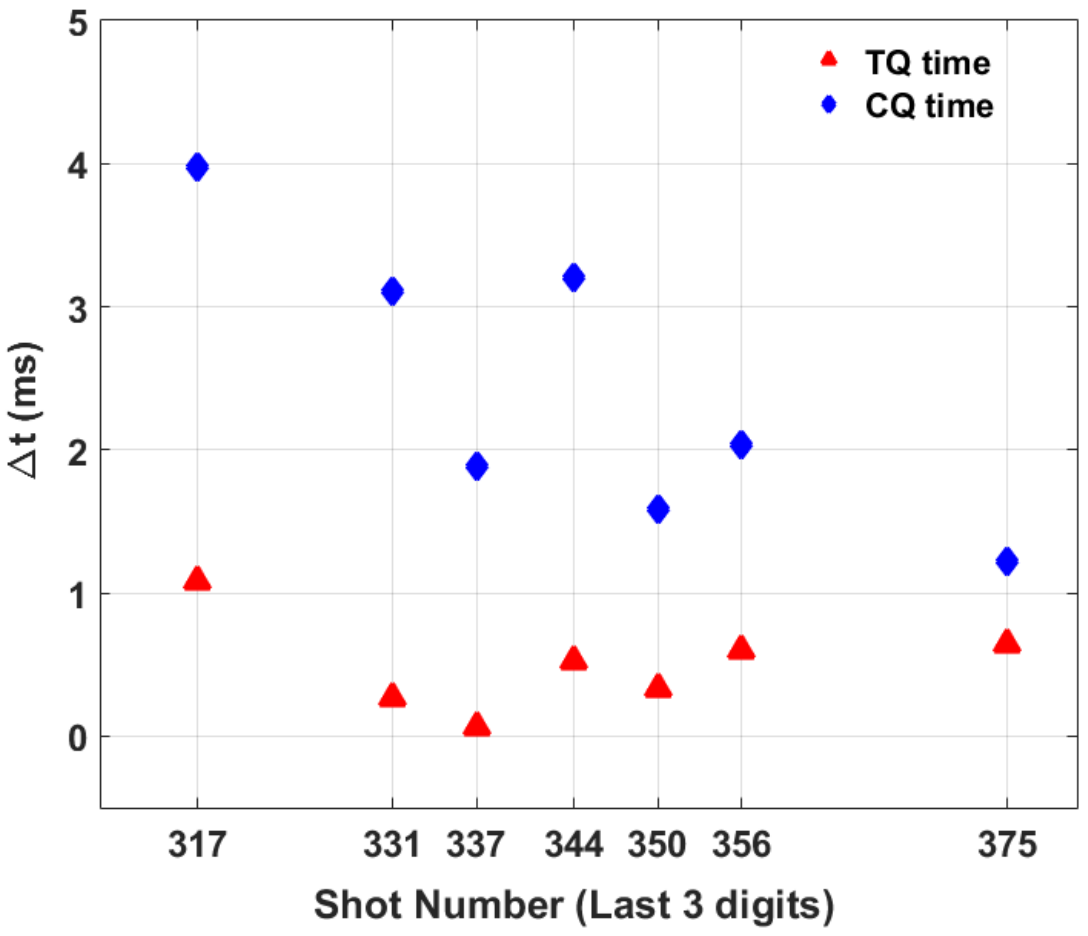

*Fig. 10. Duration of TQ and CQ in IPI induced disruption mitigation plasma shots.*

A similar difference is observed in the CQ phase. The CQ times reported for larger tokamaks are considerably longer, typically exceeding 50 ms for both ITER [29] and JET [27]. The relatively long CQ duration in these devices is associated with their larger plasma size, larger stored magnetic energy and higher plasma current. In contrast, the IPI-induced disruptions in ADITYA-U exhibit significantly shorter CQ times. Nevertheless, the dependence of the TQ and CQ durations on the injected impurity mass remains to be explored.

## 4.4. Radiated Energy and Radiated Energy Fraction

The prime objective of disruption mitigation experiments is to reduce the heat load on the PFCs and vessel walls by radiating the stored energy in the plasma. When an impurity is injected into the plasma, it absorbs the stored energy and radiates it throughout the vacuum chamber, thereby significantly reducing the heat load per unit area [30 – 31]. The total radiated power is estimated using the R-AXUV bolometer and plotted in Fig. 7 for all IPI discharges. During the disruption, the radiated power appears to be much larger than the total input power to the plasma. This occurs because the radiated power results from the simultaneous release of the stored thermal energy during the TQ and magnetic energy during the CQ, in addition to the input power coupled to the plasma. The total radiated energy is estimated by integrating the total radiated power over the disruption time interval.

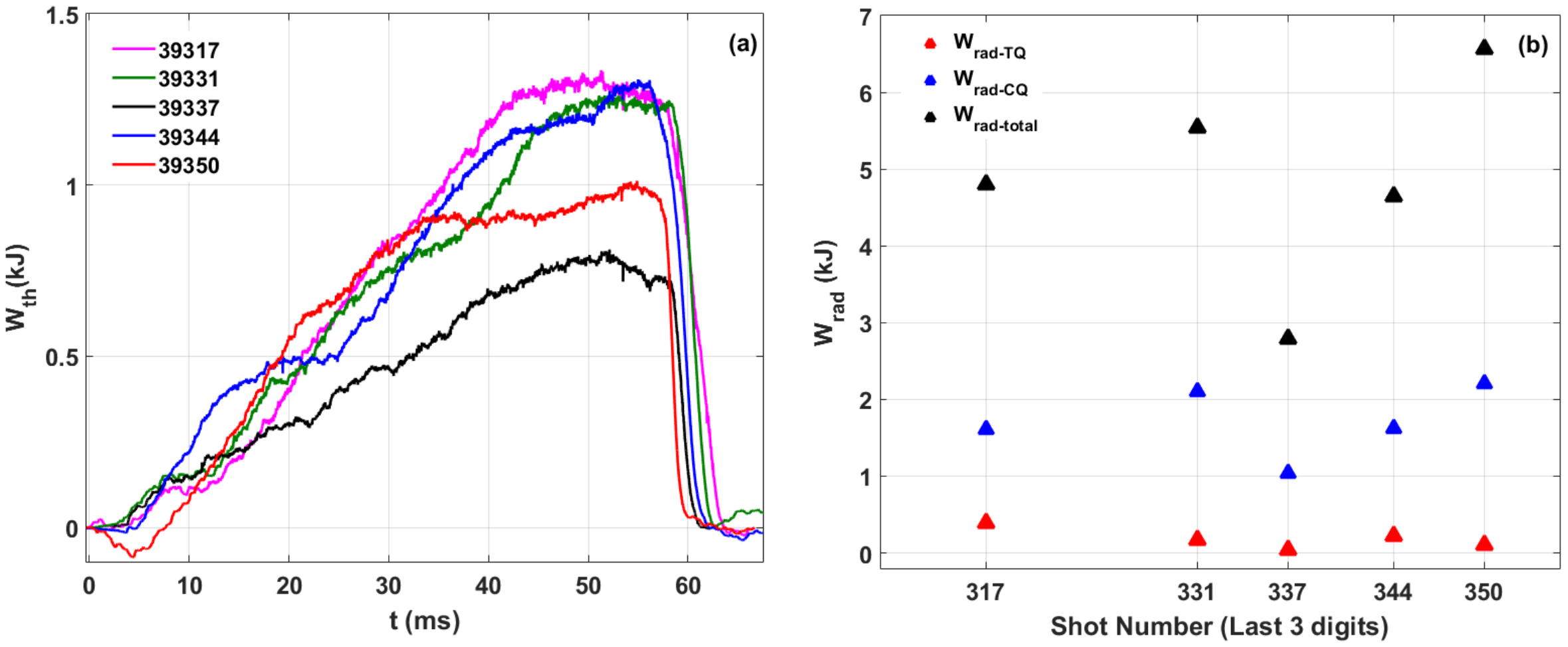

*Fig. 11: (a) Temporal profile of the stored thermal energy during IPI plasma discharges; (b) Radiated energy during the TQ and CQ phases, along with the total radiated energy, plotted against the shot number.*

The stored thermal energy obtained from diamagnetic loop diagnostic for IPI plasma shots are given in Fig. 11(a) and the total radiated energy during the TQ, CQ, and the entire disruption timescale is plotted against the shot number in Fig. 11(b). These data show that the radiated energy fraction during the CQ phase lies in the range of 40–50% of the total radiated energy during disruption mitigation, while it remains below 10% during the TQ, with the remaining radiated energy being lost during the pre-thermal-quench and current-flattening phases.

It also appears that the radiated energy during the TQ increases with increasing stored thermal energy in the plasma, which is an advantage of IPI-based disruption mitigation over SPI based disruption mitigation in the JET tokamak, where the radiated energy decreases with increasing stored thermal energy [32]. The stored thermal and magnetic energies in the plasma are also converted into radiated energy, in addition to the external ohmic energy supplied to the plasma during disruption. Therefore, the radiated fraction during disruption is defined by the following equation [33]:

$$\mathrm{f_{rad}} = \frac{\mathrm{W_{rad}}}{\mathrm{W_{th}} + \mathrm{W_M} + \mathrm{W_{ext}}} \tag{1}$$

Here, $\mathrm{W_{rad}}$ is the radiated energy during disruption time interval, while $\mathrm{W_{th}}$ and $\mathrm{W_M}$ are the pre-disruption stored thermal energy and magnetic energy in the plasma, respectively.

$\mathrm{W_{ext}}$ is the external energy given to the plasma during the disruption time. In case of ADITYA-U tokamak, only ohmic power is coupled to the plasma during disruption mitigation experiments. Therefore, $\mathrm{W_{ext}}$ can be given as:

$$\mathrm{W_{ext}} = \int_{\mathrm{t_0}}^{\mathrm{t_{end}}} \mathrm{P_{Ohmic}} \, \mathrm{dt} \tag{2}$$

Here, $\mathrm{P_{Ohmic}} = \mathrm{V_{loop}} \, . \, \mathrm{I_P}$ is the total ohmic power, while $\mathrm{t_0}$ and $\mathrm{t_{end}}$ are the disruption initiation time and end time, respectively. The stored thermal energy in the plasma just before TQ onset is estimated from diamagnetic loop diagnostic [34 – 35] given as:

$$\mathrm{W_{th}} = \frac{3}{8} \mu_0 \mathrm{R_0} \mathrm{I_P^2} \, \beta_\mathrm{P} \tag{3}$$

Here, $\mathrm{R_0}$, $\mathrm{I_P}$ and $\beta_\mathrm{P}$ are the major radius, plasma current and poloidal beta, respectively. The stored magnetic energy in the plasma is given as:

$$\mathrm{W_M} = \frac{1}{2} \, \mathrm{L} \, \mathrm{I_P^2} \tag{4}$$

Where, $\mathrm{L}$ is the total inductance and given as [36]:

$$\mathrm{L} = \mu_0 \mathrm{R_0} \left[ \frac{\mathrm{l_i}}{2} + \ln \left( \frac{8\mathrm{R_0}}{\mathrm{a}} \right) - 2 \right] \tag{5}$$

Here, $\mathrm{l_i}$ is the internal inductance of the plasma. In case of ADITYA-U tokamak, the total plasma inductance is approximately ~1.5 μH. Therefore, the total stored magnetic energy is estimated using the peak plasma current at the onset of the CQ to determine the radiated energy fraction.

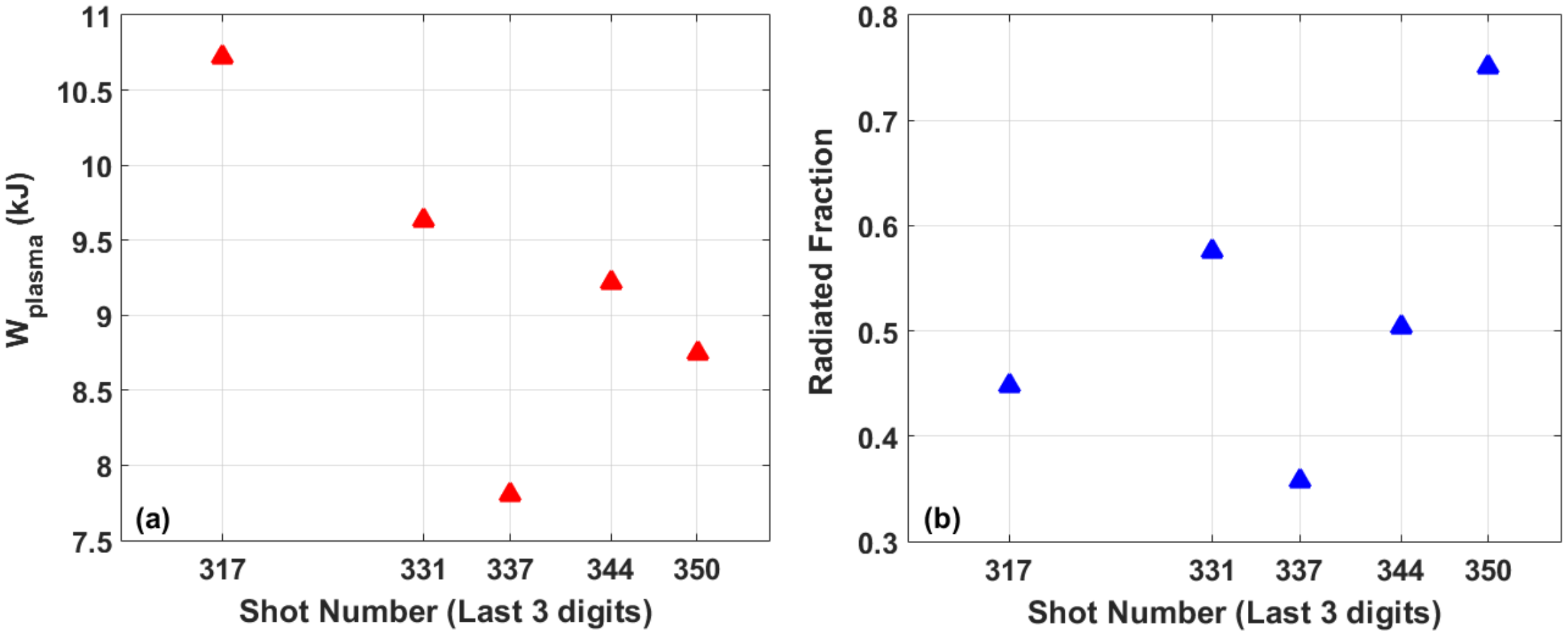

*Fig. 12: (a) Total energy dissipated; and (b) radiated energy fraction during disruption mitigation.*

The total stored thermal energy in the plasma is ≤15% of the total stored plasma energy, as shown in Figs. 11(a) and 12(a), which is consistent with the results reported for the Alcator C-Mod tokamak [37]. This indicates that the majority of the plasma energy is radiated during the current quench (CQ), as shown in Fig. 12(b). The total energy dissipated by the plasma during disruption in the IPI shots and the corresponding radiated fraction are shown in Fig. 12(a) and Fig. 12(b), respectively. The radiated energy fraction during standard plasma disruptions remains in the range of 10–20% of the total input energy during disruption and energy coupled to the plasma, whereas it increases to 35–75% during disruption mitigation experiments. The lowest radiated energy fraction is observed in shot #39337, with an injection of 250 mg of $Li_2TiO_3$, which is attributed to poor impurity assimilation within the plasma, as discussed in Section 4.1. In contrast, the highest radiated energy fraction is observed in shot #39350, with the injection of a $Li_2TiO_3$–W impurity mixture (200 mg each), which can be attributed to relatively better impurity assimilation within the plasma. Nevertheless, additional disruption mitigation experiments are required to draw a definitive conclusion regarding the dependence of the radiated fraction on the injected impurity quantity.

## 5. Conclusions

Radiation measurements in a poloidal plane during disruption mitigation experiments involving the injection of heavy solid impurities using an impurity powder injection (IPI) system were carried out using multi-channel R-AXUV and V-AXUV bolometer on the ADITYA-U tokamak. $Li_2TiO_3$ in varying quantities, tungsten (W), and mixtures of $Li_2TiO_3$–W were used as impurities in different plasma discharges to induce disruptions. The interaction of the injected impurities with the plasma edge and their subsequent penetration into the plasma core were investigated. It was observed that the impurity core-penetration time decreases with increasing injected impurity quantity. Inside-out TQ was observed in some IPI-induced disruption discharges, which could be advantageous for successful disruption mitigation in large-scale tokamaks by enhancing radiative energy dissipation and reducing heat loads on the first wall and plasma-facing components (PFCs).

The temporal evolution of the radiated power during disruption was compared with the edge heat load, revealing that the rapid TQ is followed by a high heat load on the PFCs immediately after the end of the TQ, which is considered unfavourable for disruption mitigation. Similarly, the TQ and CQ times observed in the present disruption mitigation experiments were found to be considerably shorter than those reported for larger tokamaks, such as ITER, JET, and ASDEX-U. These observations indicate that IPI-based disruption mitigation can be effective for rapid plasma termination. However, further optimization of the associated heat loads and electromagnetic forces must be explored by selecting suitable impurity types and mixtures based on their ablation, ionization, and assimilation characteristics, as well as their injection speeds. Such studies are essential for extending this approach to larger tokamaks, such as ITER and DEMO, and ensuring effective disruption mitigation.

The radiated energy and radiated energy fraction were estimated during the disruption. It was found that the radiated energy during the TQ remains below 10% of the total radiated energy, whereas the CQ phase contributes approximately 40 – 50 %. The total radiated fraction during disruption lies in the range of 35 – 75%. However, additional disruption mitigation experiments are required to establish a definitive relationship between the radiated fraction and the injected impurity quantity. Fast-frame camera observations show that some impurity particles exit the plasma and strike the limiter located on the radially inward side, indicating incomplete assimilation of the injected $Li_2TiO_3$, W, and their mixture. However, the assimilation of solid powder impurities in tokamak plasmas is not yet fully understood. This partial assimilation may contribute to the estimated lower radiated energy fraction and high heat load on the PFCs. Therefore, the use of low-Z solid impurity powders, such as boron and carbon, is recommended for future IPI disruption mitigation experiments to achieve more effective ablation, ionization, and assimilation within the plasma, thereby enhancing the radiated energy fraction and reducing the heat load on plasma-facing components (PFCs). Furthermore, the injection of low-Z impurities may increase the plasma electron density through their relatively easier ionization, potentially contributing to runaway electron suppression.

## Acknowledgements

The authors would like to sincerely thank the Drafting Section for their support in the CAD design of the AXUV bolometer and the IPR Workshop Department for their efforts in the development of the bolometer assembly and its auxiliary components. The authors also gratefully acknowledge the Electronics Department for their contribution to the development of the AXUV bolometer electronics.